\documentclass[%
 aip,
 amsmath,amssymb,
 reprint,%
]{revtex4-1}

\usepackage{graphicx}
\usepackage{dcolumn}
\usepackage{bm}

\usepackage[utf8]{inputenc}
\usepackage[T1]{fontenc}
\usepackage{mathptmx}
\usepackage{etoolbox}
\usepackage{xcolor} 
\usepackage{nomencl}
\usepackage[normalem]{ulem}
\usepackage{hyperref}

\makenomenclature

\usepackage{etoolbox}
\renewcommand\nomgroup[1]{%
  \item[\bfseries
  \ifstrequal{#1}{V}{Variables}{%
  \ifstrequal{#1}{G}{Physical properties}{%
  \ifstrequal{#1}{P}{Parameters}{%
  \ifstrequal{#1}{L}{Lengths}{%
  \ifstrequal{#1}{S}{Subscripts}{}}}}}%
]}
\newcommand{\DMR}[1]{\textcolor{black}{#1}}
\newcommand{\del}[1]{}
\makeatletter
\def\@email#1#2{%
 \endgroup
 \patchcmd{\titleblock@produce}
  {\frontmatter@RRAPformat}
  {\frontmatter@RRAPformat{\produce@RRAP{*#1\href{mailto:#2}{#2}}}\frontmatter@RRAPformat}
  {}{}
}%
\makeatother
\begin{document}

\preprint{AIP/123-QED}

\title[On the structure of steady one-dimensional liquid-fueled detonations]{On the structure of steady one-dimensional liquid-fueled detonations}
\author{D. Martínez-Ruiz}
 \email{daniel.mruiz@upm.es.}
\affiliation{ 
Universidad Politécnica de Madrid, 28040, Madrid, Spain 
}%

\date{\today}

\begin{abstract}


This paper presents a comprehensive analysis of the structure of fuel-spray planar detonations, the main purpose being the identification of the parametric values that enable steady propagation. The analysis makes use of a multi-continua Eulerian-Eulerian formulation that accounts for momentum, energy and mass exchange between the gaseous and disperse phases, with attention directed to configurations exhibiting two-way coupling. The main effects of the two-way coupling interactions are explored and distinguished propagation limits are identified, thereby clarifying the consequences of previous simplified theoretical descriptions. The analysis of the post-shock relaxation region reveals, in particular, that energy transfer associated with additional compression work, thermal conduction and vaporization of fuel particles in the induction region alter Chapman-Jouguet conditions in several ways, which may be key to detonation failure in numerous real-life scenarios. 
\end{abstract}

\maketitle
\noindent\fbox{\parbox{0.96\columnwidth}{\footnotesize
\textbf{Corrected version.} This version corrects errors in Eqs.~(5), (23) and (27) of the published article, which affected the results shown in Figs.~3 and 9--11. The qualitative conclusions are unchanged. An Erratum has been submitted to \textit{Physics of Fluids}.\\[3pt]
This article may be downloaded for personal use only. Any other use requires prior permission of the author and AIP Publishing. The original article appeared in D.~Mart\'inez-Ruiz, Phys. Fluids \textbf{35}, 086122 (2023) and may be found at \href{https://doi.org/10.1063/5.0162358}{https://doi.org/10.1063/5.0162358}. 
}}
\smallskip

\nomenclature[V]{$a$}{Particle radius}
\nomenclature[G]{$B$}{Reactive pre-exponential factor}
\nomenclature[G]{$c$, $c_p$}{Specific heats}
\nomenclature[V]{$f_x$}{Drag force}
\nomenclature[V]{$h$}{Enthalpy}
\nomenclature[G]{$L_v$, $l_v$}{Latent heat of vaporization}
\nomenclature[V]{$\dot{m}_p$, $\lambda$}{Vaporization rate}
\nomenclature[V]{$M$}{Mach number}
\nomenclature[V]{$n$}{Droplet number density}
\nomenclature[V]{$p$}{Pressure}
\nomenclature[G]{$Q$}{Heat release per unit mass of fuel consumed}
\nomenclature[G]{$\nu$}{Kinematic viscosity}
\nomenclature[G]{$D_T$}{Thermal diffusivity}
\nomenclature[G]{$\gamma$}{Specific heats ratio}
\nomenclature[V]{$\dot{q}_p$}{Heat transfer}
\nomenclature[P]{$s$, $S$}{Stoichiometric parameter}
\nomenclature[P]{${\rm St}$}{Stokes number}
\nomenclature[P]{${\rm Pr}$}{Prandtl number}
\nomenclature[P]{${\rm Le}$}{Lewis number}
\nomenclature[V]{$T$}{Temperature}
\nomenclature[G]{$T_B$}{Boiling temperature}
\nomenclature[G]{$W$}{Molecular mass}
\nomenclature[V]{$u$}{Velocity}
\nomenclature[V]{$Y_j$}{Mass fraction of species \textit{j}}
\nomenclature[P]{$\alpha$}{Mass-loading ratio}
\nomenclature[P]{$\beta$}{Zeldovich number}
\nomenclature[V]{$\rho$}{Density}
\nomenclature[S]{-$o$-}{Post-shock conditions}
\nomenclature[S]{-$1$-}{Pre-shock conditions}
\nomenclature[S]{-$p$-}{Particle variable}
\nomenclature[S]{-$v$-}{Fuel vapor}
\nomenclature[S]{-$O$-}{Oxidizer}
\nomenclature[S]{-$s$-}{Particle surface}
\nomenclature[L]{$\ell_v$}{ Vaporization length}
\nomenclature[L]{$\ell_a$}{ Accommodation length}
\nomenclature[L]{$\ell_h$}{ Heating length}
\nomenclature[L]{$\ell_i$}{ Induction length}
\nomenclature[V]{$\dot{\omega}$, $\dot{\Omega}$}{Reaction rate}
\nomenclature[V]{$x$, $\eta$}{Longitudinal coordinate}

\printnomenclature

\section{\label{sec:level1} Introduction}

The original theoretical studies of detonation structures are attributed to Zeldovich, von Neumann and Döring in the early 1940's, hence the name ZND structure for planar steady detonations. In particular, it consists of a traveling shock wave followed by an induction region that precedes the chemical reaction of the mixture. The significance of the ZND model lies in its ability to offer a structured approach for comprehending the physics underlying detonation waves. Although \DMR{\del{the structure of}} real detonations deviate\DMR{\del{s}} from the idealized one-dimensional steady theoretical construct, with the presence of three-dimensional complex structures and unsteadily moving triple points at the shock surface, the one-dimensional model still serves as a valuable tool for first-order exploration.

The self-sustained  detonation reaches the Chapman-Jouguet (CJ) propagating conditions when sonic flow is produced after the reaction through thermal expansion, achieving the independence of downstream events. This particular state is enabled by the exothermic chemical reaction, which remains coupled with the leading shock in successful detonations. In fact, experiments indicate that detonations propagate at an average velocity within approximately 1-2\% of the value predicted by the one-dimensional CJ theory \cite{Fickett2000}. Nevertheless, foreign elements comprised in the flow such as dust particles, liquid drops or aerosols can produce first-order departures from expected predictions and are an intense field of study \cite{meng2021distributions,jourdaine2022investigation,wen2022propagation}. In a similar vein, a steady one-dimensional theory can be employed to conduct a comprehensive analysis of characteristic scales describing the flow in liquid-fueled detonations. The analysis benefits from isolating the dominant effects that occur in the non-equilibrium region beforehand, such as particle drag, heat conduction, mass transfer, and reaction, and their contribution to the development of stable CJ conditions. 

In particular, the theoretical extension to the disperse liquid phase detonation is simplified by certain considerations. First, the large density difference between phases imposes that a small volume of liquid is only needed to provide a significant amount of reactive mixture, which prescribes a dilute character to the spray. In turn, the amount of oxidizer burnt per unit of fuel mass consumed is typically greater than unity, relaxing even more the dilution requirements. It is also advisable to ensure that the droplets crossing the shock have a sufficiently small Weber number {  ${\rm We} \lesssim 12$ (associated with small-size particles) such that droplet breakup processes can be approximately disregarded in the vibrational regime \cite{pilch1987use,theofanous2011aerobreakup,Sharma2021,duke2021evaporation}. This assumption implies that shock-wave intensity is limited to upper bound characteristic values of $M\simeq 3 - 4$, such that inertial forces from slip velocities of the particles with the flow can be balanced through surface tension of the liquid phase for droplet radius of several microns $a\simeq 1-5 \mu m$ of liquids such as water or methanol. However, the present description based on post-shock conditions could also incorporate the droplet fragmentation sizes produced by the separate aerobreakup problem for given upstream droplet-shock conditions. In that case, consideration of the characteristic breakup time or length scale, and its dynamics, should also be included in the analysis.  }

\begin{figure}[t!]
\centering
\includegraphics[width=\linewidth]{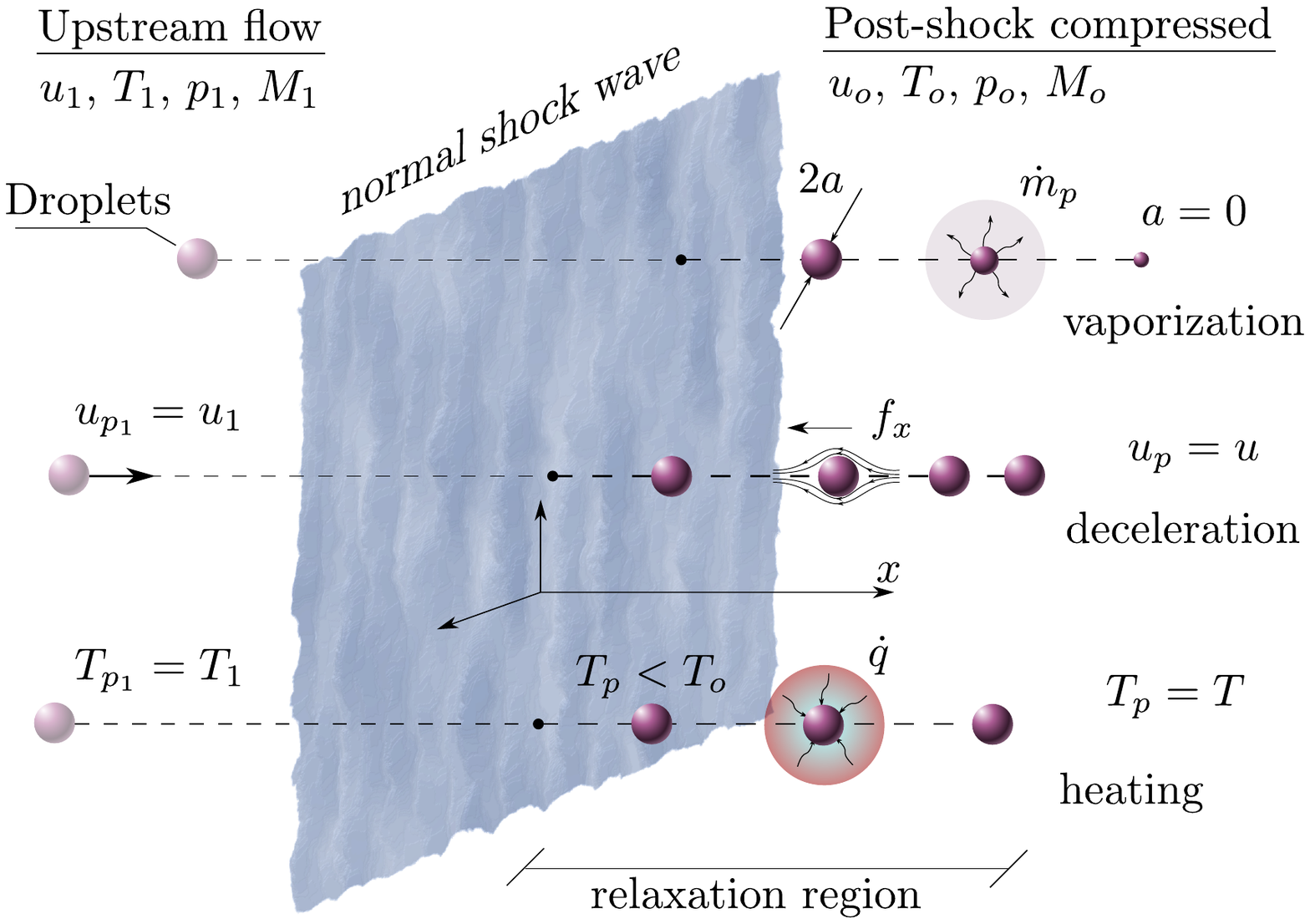}
\caption{   Sketch of the two-phase interactions in the fixed reference frame of a planar shock traversing a droplet laden flow.}
\label{fig:3Dsketch}
\end{figure}

Under such simplifying conditions of finely atomized and mixed liquid, the individual particle's radius, velocity and temperature remain firstly unaffected by the shock passage and the compression of the gas, thereby providing a consistent starting point, along with the Rankine-Hugoniot equations for the gas phase, to describe the post-shock flow. However, the collective effect over the gaseous carrier has a non-negligible impact. \DMR{\del{This approximation addresses the fact that a relaxation region must appear in which drag forces decelerate the particles to the compressed flow velocity and heat transfer rises their temperature to their thermal equilibrium with the carrier, see Fig.~\ref{fig:3Dsketch}.}}

First approaches addressed the response of shock waves in dusty gas flows when drag effects are present in the two-phase coupling \cite{carrier1958shock}, but soon other effects, such as heat transfer, were incorporated to non-reactive particle-laden flows \cite{rudinger1964some, marble1970dynamics}. The particles traversing the shock wave are typically considered to remain unaffected and preserve their speed and temperature prior to the shock. This approximation addresses the fact that a relaxation region must appear in which drag forces decelerate the particles to the compressed flow velocity and heat transfer rises their temperature up to thermal equilibrium with the carrier\DMR{, see Fig.~\ref{fig:3Dsketch}.} Nevertheless, the exchange of mass between phases must then be considered to account for the vaporization processes \cite{evans1971shock, kersey2010effect}, which also alters the thermal energy exchange. Finally, some other works have incorporated the  reactive nature to one-dimensional detonations either for particles \cite{fan1989comprehensive} or droplets \cite{kailasanath2006liquid, lu2004heterogeneous,williams1961structure}, reporting small discrepancies with the CJ approximation when the droplet size is sufficiently small \cite{dabora1969drop}. Specially, most studies are limited to the consideration of selected dimensional values of their complete parametric set in their analyses of behavioral dependency \cite{zhang2020effects,huang2020interactions,meng2023structure}.

A generalized and systematic study on the characteristic length scales and controlling parameter has proven useful in numerous works related to two-phase Eulerian-Eulerian problems \cite{sanchez2015role,linan2015regimes,dounia2021time,omar2022controlling}. However, analogous analyses on the mechanisms that appear in the physical problem related to the accommodation, heating and vaporization times, and their competition with the typical induction length of detonations are yet to be offered. For this purpose, the present work considers a multi-continua formulation, given that mono-disperse particles can be adequately distributed in space, with inter-particle distances $l_p$ much smaller than the macroscopic length-scale of the problem $L$, but still much larger than the particle radius $a\;$~\cite{martinez2013dynamics}. This limit enables an Eulerian formulation of the disperse phase, which acts as an ideal continuous media when disregarding inter-particle interactions.

Although the stability and propagation of real detonations differ from the theoretical construct, the one-dimensional structure model serves the purpose of first-order exploration and simplified benchmark used here. In addition, a comprehensive study of the characteristic scales of the flow produced by momentum, energy and mass exchange is reported below. Controlling parameters are first identified through the accommodation, heating and vaporization times of disperse particles over a carrier gas, and finally explored to characterize the flow in terms of the particle number density, slip velocity, temperature difference, local composition and thermo-physical properties.
Moreover, this analyses provide the base flow state and global information on the parametric space to direct adequately future efforts on linear stability studies, as a natural extension to \DMR{the seminal work of Lee~\&~Stewart}\cite{lee1990calculation}. These results may also open the path to additional research on curvature and non-1D effects in liquid-fueled detonations, disrupting the base structure and leading to unsteady propagation or failure.

In this work, first, a detailed formulation of the steady one-dimensional multi-continua problem (gas carrier and disperse particle phase) is presented. The subsequent scaling analysis and non-dimensional parameter reduction is then offered to identify the controlling physical processes and their related effects. The reader can later find a comprehensive study of the different inter-phase exchange mechanisms and some directions to evaluate the suitability of the mathematical modeling of such processes. Finally, results and discussion are provided upon the incorporation of the chemical kinetics, which allows to explore the steady CJ configurations under variation of the main controlling parameters. The latter are identified to affect separately the relaxation layer structure and the final equilibrium state.

\section{Formulation}
Simplified Eulerian-Eulerian descriptions  are characterized by their accurate representation of complex dynamics in two-phase flows when following unsophisticated assumptions \cite{martinez2013dynamics,jourdaine2022investigation}. In the spirit of providing a fast scaling tool for first-order analyses, these approaches rapidly outrun high-fidelity simulations in terms of computational cost and available theoretical insight. In this work, the gas phase will picture the 1-D steady-state approximation of inviscid reactive flow regimes that appear after the infinitely thin discontinuity of the non-reactive shock wave. In turn, the liquid phase is assumed to be formed by a dilute monodisperse spray, such that the liquid volume fraction
\begin{equation}
    \psi = \frac{\displaystyle  \frac{4\pi}{3} a^3}{\displaystyle l_p^3 - \frac{4\pi}{3}a^3} \ll 1,
\end{equation}
where $a$ is the droplet radius, and $l_p$ the characteristic inter-particle distance. \DMR{The latter length allows us} to define the number of discrete elements per unit volume or particle number density, $n = l_p ^{-3}$.
Therefore, as the particle density is much larger than the gaseous phase $\rho_p/\rho \sim \mathcal{O}(10^3) $, the mass-loading ratio of disperse phase to carrier gas
\begin{equation}
    \alpha = \displaystyle \frac{4 \pi}{3} a^3 n \frac{\rho_p }{\rho},
\end{equation}
can be of order unity {  for small liquid volume fractions}. All things considered, a two-continua formulation for the two-phase flow can be used if characteristic scales obey the separation $L\gg l_p \gg a$.

\subsection{Gas phase}
The gaseous flow variables, velocity $u$, density $\rho$, pressure $p$, temperature $T$ and {  species mass fraction $Y_i\,$,} are provided by the gas phase conservation equations for steady one-dimensional flows along the $x$ direction, which read 
\begin{eqnarray}
\frac{d}{d x}(\rho u) &=& n \dot{m}_p, \\
\frac{d}{d x}(\rho u^2) &=& -\frac{dp}{d x} + n \dot{m}_p u_p - n f_x, \\
\frac{d}{d x}(\rho u h) &=& u \frac{d p}{d x} + \DMR{n \dot{m}_p \frac{(u_p-u)^2}{2}} - n f_x (u_p - u) \nonumber \\ & & - n\left[\dot{m}_p (L_v - \DMR{c} T_p) + \dot{q}_p \right] + Q \dot{\omega} \\
\frac{d}{dx}(\rho u Y_v) &=& n \dot{m}_p - \dot{\omega} \\
\frac{d}{dx}(\rho u Y_O) &=& - s \dot{\omega},
\end{eqnarray}
 respectively for continuity, momentum, enthalpy $h$, fuel vapor species $Y_v$ and oxidizer species $Y_O$. Specifically, $L_v$ is the latent heat of vaporization, \DMR{$c$ the specific heat of the disperse phase}, $u_p$ is the particle velocity, $T_p$ is the particle temperature, $Q$ the heat release per unit mass of fuel consumed and $s$ the amount of oxidizer consumed per unit mass of fuel. In addition, the following equations of state must be provided, 
 \begin{eqnarray}
 p = \rho R T,  \qquad h = c_p T,
 \end{eqnarray}
for ideal \DMR{calorically} perfect gases, with $R$ the \DMR{specific} constant of the gas \DMR{and $c_p$ the specific heat at constant pressure}. Moreover, the source terms of mass - vaporization rate $\dot{m}_p$, momentum - drag force $f_x$, and energy - heat transfer $\dot{q}_p$, need additional modelling together with the chemical reaction rate $\dot{\omega}$. First, the vaporization rate is written as
\begin{equation}
    \dot{m}_p = 4\pi a \frac{k}{c_p} \lambda, \quad {\rm where } \quad
    \lambda = \frac{1}{{\rm Le}_v} \log\left(\frac{1-Y_v}{1-Y_{v,s}}\right),
\end{equation}
given by the Stefan flow for a mass fraction of vapor on the droplet surface $Y_{v,s}\,$, with ${\rm Le}_v$ the Lewis number of the vapor fuel \DMR{and considering constant conductivity $k$}. The \DMR{vapor mass fraction at the droplet surface} is provided by the Clausius-Clapeyron relation \DMR{for a constant latent heat of vaporization}, 
\begin{equation}
    Y_{v,s} = ({W_v}/{W_s})\exp\left(\frac{L_v}{R T_B} - \frac{L_v}{R T_p}\right)
\end{equation}
with $T_B$ the boiling temperature, $W_v$ the molecular mass of the vapor fuel and $W_s = (Y_{v,s}/W_v + Y_{O,s}/W_O)^{-1}$ the molecular mass of the mixture at the droplet surface. Other vaporization models such as the logarithmic transfer-number empirical formulas \cite{sirignano1983fuel} and subsequent corrections for non-ideal and radiation effects \cite{fang2019multi,millan2021theoretical} are worth-mentioning for their fruitful results in reproducing vaporizing processes. However, the characteristic squared-diameter vaporization behavior \cite{nomura1996experimental} of isolated droplets is not necessarily met in complex flows subject to collective droplet effects and combination of multiple rates under ambient vaporization or combustion-assisted phase change \cite{lee1992experimental}.

 \begin{figure*}[ht!]
\centering
\includegraphics[width=0.9\textwidth]{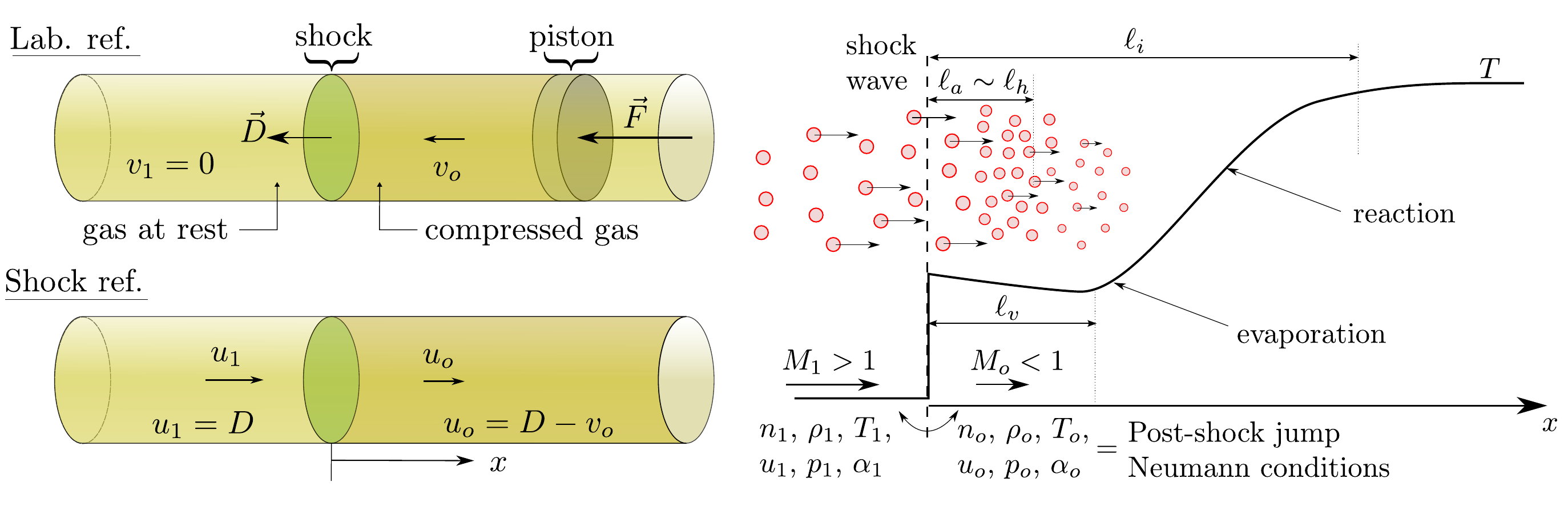}
\caption{Sketch of the impulsive piston problem (left) and ZND detonation with a monodisperse fuel spray (right).}
\label{fig:sketch}
\end{figure*}

Second, drag-force modeling $f_x$ must be provided. First endeavors may consider Stokes flow \DMR{over a sphere} for a velocity difference between the gas and liquid phase $(u-u_p)$, if the particle-based Reynolds number is small $\rm Re_p\lesssim 1$,
 \begin{equation}
f_x = 6 \pi \mu a (u-u_p),
\end{equation}
with $\mu$ the viscous coefficient of the gaseous phase.
Nevertheless, for large Reynolds numbers of the particles $\rm Re_p\gg1$ the drag equation can be substituted by $f_x = \rho C_D a^2 (u-u_p)^2 $, without qualitative changes in the character of the results.

Moreover, the heat transferred from the gas phase $\dot{q}_g = 4 \pi k a (T-T_p) \text{Nu} = \dot{q}_p + L_v \dot{m}_p $ includes the heating rate for each particle and the additional phase-change energy transfer proportional to the latent heat of vaporization $L_v$. The particle heating rate is then expressed as 
\begin{equation}
    \dot{q}_p = 4\pi k a \left(\frac{T-T_p}{e^\lambda - 1}- \frac{L_v}{c_p}\right)\lambda,
\end{equation}
with $\lambda / (e^\lambda -1 )$ the Nusselt number of an evaporating sphere, Stefan flow accounted for.
Finally, the reaction rate will be described with a 1-step irreversible global Arrhenius model, 
\begin{equation}
    \dot{\omega} = B \rho Y_v Y_O \exp\left(-\frac{E_a}{R T}\right),
\end{equation}
where $B$ is the pre-exponential factor, and $E_a$ the activation energy. The selection of the chemical kinetics model characterizes the typical induction time of the mixture at hand, $t_i$, which will be used below as the main scaling \DMR{magnitude} of the reactive problem. 
 
{  The current selection of simplified modeling may not be able to render appropriate results for quantitative comparison with real-life scenarios, which, on the other hand, are unavailable to the best of the author's knowledge. It should be mentioned that enormous efforts to perform complicated experimental studies have focused on the interaction of aerosols of liquid fuels with shocks and their consequent ignition processes \cite{haylett2012ignition,hargis2021high}, with no direct confirmation of detonation appearance even in gas mixtures \cite{figueroa2021dual}.

Nevertheless, the lack of available experimental measurements of droplet size distribution and detailed flow field profiles near the passing shock does not hinder the present effort of describing qualitatively the physically consistent structures that should form in liquid-fueled detonations.}

\subsection{Disperse phase}
The evolution of the particles could be described using a Lagrangian formulation,
\begin{eqnarray}
\frac{4\pi}{3}\rho_p \frac{d a^3}{dt} &=& - \dot{m}_p, \label{eq:disp_lagr_a}
\\
\frac{4\pi}{3}\rho_p a^3 \frac{d u_p}{dt} &=& f_x, \\
\frac{4\pi}{3}\rho_p a^3 c \frac{d T_p}{dt} &=& \dot{q}_p,
\label{eq:disp_lagr_T}
\end{eqnarray}
 where $c$ is the specific heat of the either solid or liquid particle. The change of radius, velocity and temperature should be solved for each individual object in terms of the mass, momentum and heat exchange models.

 Nevertheless, direct transformation of the Lagrangian set of equations into a continuous Eulerian formulation \DMR{through} $d/dt = \partial/\partial t + u_p \partial/\partial x$, and substitution of the source terms, allows to rewrite in the steady-state case
\begin{eqnarray}
 u_p \frac{d a}{d x} &=& - \frac{\rho D_T}{\rho_p a}\lambda, \\
u_p \frac{d u_p}{dx} &=& \frac{9}{2}\frac{\rho \nu}{\rho_p a^2} (u-u_p), \\
 u_p \frac{d T_p}{dx} &=& 3 \frac{\rho c_p D_T}{\rho_p c a^2} \left(\frac{T-T_p}{e^\lambda -1} - \frac{L_v}{c_p}\right)\lambda,
\end{eqnarray}
where $\nu = \mu/\rho$ is the kinematic viscosity and $D_T = k/(\rho c_p)$ the thermal diffusivity of the gas. An additional conservation equation in the continuous media framework can be derived for the droplet number density, 
\begin{equation}
    \frac{d}{dx}(n u_p) = 0.
\end{equation}

The complete set of equations is used to study a classical impulsive piston configuration, as shown in Fig.~\ref{fig:sketch}. 
This scenario serves us as the ideal benchmark for first-order analysis and scale competition on two-phase flow detonation studies. The problem of interest involves a surface moving at a given speed, which produces a shock wave that propagates with velocity $D$ over the stagnant gas ($v_1 = 0$) at ambient conditions $T_1 = 300$~K and $p_1 = 1$~bar. \DMR{Correspondingly, on the shock-wave reference frame, a flow moving at speed $u_1$ feeds the shock-wave discontinuity}. Accordingly, the velocity of the particles reaching the shock is $u_{p1}=u_1$, given the equilibrium with the carrier at the undisturbed initial conditions. Post-shock conditions (also referred to as Neumann conditions) provided by the subscript $o$, are then expressed as functions of the incoming Mach number $M_1 = u_1/\sqrt{\gamma R T_1}$, and specific heats ratio $\gamma = c_p/c_v$ through the well-known Rankine-Hugoniot relations for velocity $u_o/u_1 = \rho_1/\rho_o = f_u(M_1,\gamma)$, pressure $p_o/p_1 = f_p(M_1,\gamma)$, temperature $T_o/T_1 = f_T(M_1,\gamma)$, and Mach number $M_o = f_M(M_1,\gamma)$.

\subsection{Separation of scales}

On the one hand, the main length scale of the \DMR{detonation structure} is given by the induction time, which can be used together with the post-shock speed $u_o$ to write the characteristic induction length $\ell_i \sim u_o t_i$. On the other hand, the coupling processes between phases involve three physical time scales, \DMR{namely the} vaporization time $t_{ v} \sim  \rho_p a^2 /(\rho D_T)$, the accommodation or particle acceleration time $t_a \sim {2}{\rho_p a^2}/(9{\rho}{\nu})$, and the heating time $t_{ h} \sim \rho_p a^2 c/(3 \rho D_T c_p)$, as extracted from eqs.~\eqref{eq:disp_lagr_a}-\eqref{eq:disp_lagr_T}. The associated length scales of the disperse phase evolution are thus, the vaporization length $\ell_v \sim u_o t_v$, accommodation length $\ell_a \sim u_o t_a$ and heating length $\ell_h \sim u_o t_h$. Their direct competition defines, \DMR{use made of} Prandtl number ${\rm Pr} = \nu/D_T$, the ratios 
\begin{equation*}
\frac{\ell_a}{\ell_v} = \frac{t_a}{t_v} = \frac{2}{9\, {\rm Pr}}, \quad{\rm and}\quad \frac{\ell_a}{\ell_h} = \frac{t_a}{t_h} = \frac{2 c_p}{3 c \, {\rm Pr}},    
\end{equation*}
which in most practical cases of liquid fuels yield values of order unity.

Typically, the characteristic droplet acceleration time given by the sphere viscous drag problem is confronted to the main flow time to give the Stokes number $\DMR{{\rm St}} = {t_a}/{t_i}= \ell_a/\ell_i$, \DMR{quantifying} the inertia of the droplets relative to the chemical reaction scales. It is thus extensible to the competition of the rest of the relaxation processes that, $\ell_i/\ell_v = 2/(9 \,{\rm Pr}\, {\rm St})$ and $\ell_i/\ell_h = 2 c_p/(3 c \,{\rm Pr}\,{\rm St})$. Furthermore, the post-shock Mach number (at Neumann spyke conditions) will be an additional key parameter to analyze the problem, be $M_o = u_o/\sqrt{\gamma R T_o}$. Note that the latter can be directly derived for a normal shock wave given the upstream Mach number $M_1$, which may also be used  interchangeably.

Therefore, the dimensionless coordinates are $\eta = x/\ell_i$ for space, and $\tau = t/(\ell_i/u_o)$ for time. In addition, the dimensionless flow variables are referred to post-shock values\DMR{\del{, noted with subscript $o$}}, namely $\rho' = \rho/\rho_o$, $u' = u/u_o$, $T' = T/T_o$, $p' = p/(\rho_o u_o^2)$, $Y'_O = Y_O/Y_{Oo}$, $a' = a/a_o$, $n' = n/n_o$, $T'_p = T_p/T_o$, $u'_p = u_p/u_o$. Finally, some dimensionless parameters appear, specifically $\DMR{Q'} = Q/c_p T_o$, $S=s/Y_{Oo}$, $T'_B = T_B/T_o$ and $l_v = L_v/(c_p T_o)$.

All things considered, the two-way coupled set of equations can be written in dimensionless form, first for the gas phase,
\begin{eqnarray}
\frac{d}{d \eta}(\rho u) &=& \frac{2}{3}\frac{\alpha_o n a \lambda}{\rm Pr \,St}, \label{eq:cont_dim}\\
\frac{d}{d \eta}(\rho u^2 +p) &=& \frac{\alpha_o n a }{St}\left(\frac{2}{3}\frac{u_p \lambda}{\rm Pr} - (u-u_p) \right), \label{eq:mom_dim}\\
\frac{d}{d \eta}(\rho u T) &=& \DMR{Q}\dot{\Omega } + (\gamma -1 ) M_o^2  \left[u \frac{dp}{d\eta} + \right. \nonumber \\
& & \left.  + \frac{\alpha_o n a }{\rm St}\left(\DMR{\frac{2}{3}\frac{\lambda}{\rm Pr}\frac{(u_p-u)^2}{2} } + (u-u_p)^2\right)\right]  \nonumber \\
& & - \frac{2}{3}\frac{\alpha_o n a\lambda}{\rm Pr \, St}\left(\frac{T-T_p}{e^\lambda - 1} - \DMR{\frac{c}{c_p}}T_p \right), \label{eq:ene_dim}\\
\frac{d}{d \eta}(\rho u Y_v) &=& \frac{2}{3}\frac{\alpha_o n a \lambda}{\rm Pr \, St} - \dot{\Omega}, \label{eq:yv_dim} \\
\frac{d}{d \eta}(\rho u Y_O) &=& - S\dot{\Omega},\label{eq:yo_dim}\\
p &=& \frac{\rho T}{\gamma M_o^2} \label{eq:state_dim}
\end{eqnarray}
where the tildes denoting dimensionless variables have been dropped for convenience. The dimensionless reaction rate is expressed as,
\begin{equation}
    \dot{\Omega} = \DMR{\beta^{-1}} \rho Y_{Oo} Y_O Y_v \exp[\beta(1-1/T)],
\end{equation}
with $\beta = E_a/R T_o$ \DMR{the reduced Zel'dovich number}. The use of the dimensionless parameters and variables presented above enables the direct identification of the characteristic induction length as $\DMR{\ell_i} = \beta^{-1}(u_o/B)e^\beta$, \DMR{representative of the purely gaseous problem. This length is} absorbed into the left-hand-side $\eta$ derivatives of eqs.~\eqref{eq:ene_dim}-\eqref{eq:yo_dim} as a cleaner reduction of the parametric set.

\begin{figure*}[t!]
\centering
\includegraphics[width=0.9\textwidth]{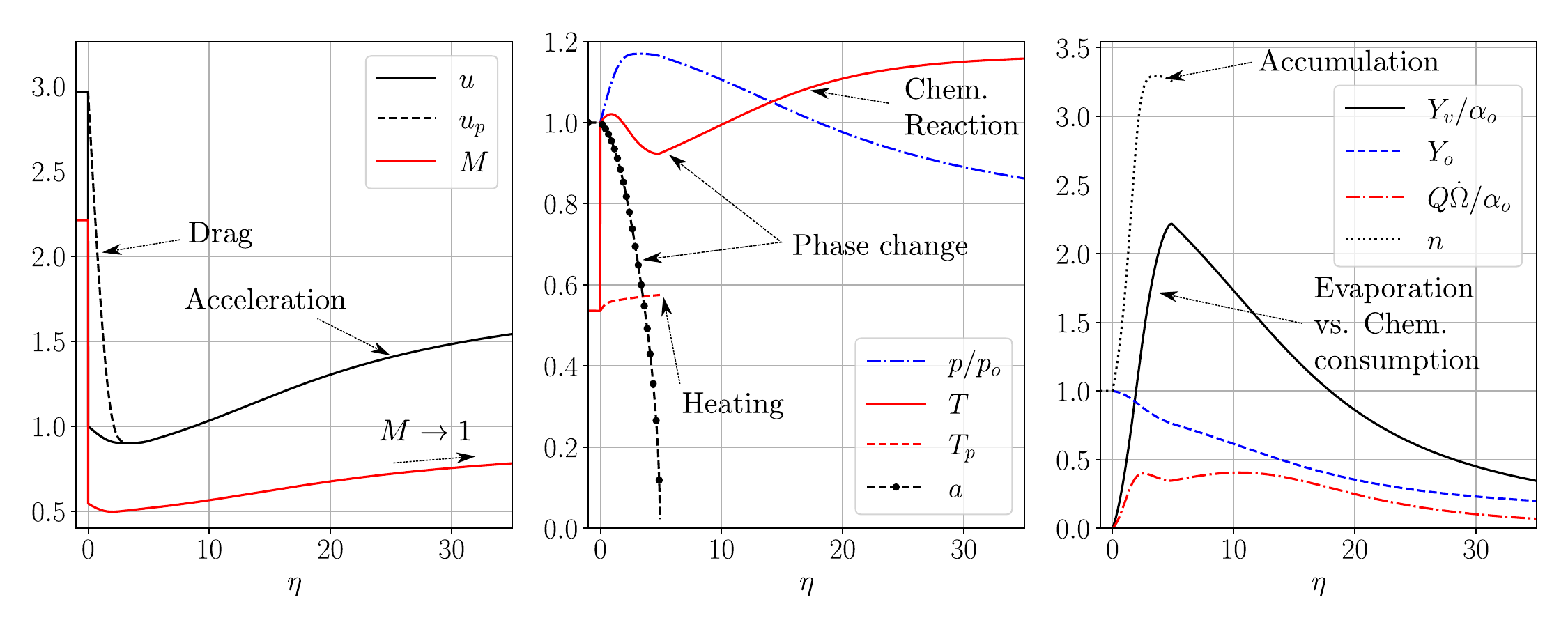}
\caption{Sample computation of the Chapman-Jouguet condition \DMR{($M_{1_{\rm CJ}} = 2.212$ or $M_{o_{\rm CJ}} = 0.545$)} for ${\rm St} = 0.5$ and $\alpha_o = 0.05$.} 
\label{fig:sample}
\end{figure*}

Additionally, it should be noted that the mass-loading ratio $\alpha_o = (4\pi/3) a_o^3 n_o (\rho_p/\rho_o)$ is referred to post-shock gas conditions. Even though the originally injected amount of liquid fuel mass can be comparable to the gaseous mass in reactive applications $\alpha\sim O(1/S)$, the post-shock mass loading ratio is typically much smaller $\alpha_o = (\rho_1/\rho_o) \alpha  \ll 1 $, provided that the shock intensity is large and the gas is instantaneously compressed through the shock, while the droplet size and distribution are considered to remain unaffected through the shock discontinuity. Secondly, the dimensionless set of evolution equations for the liquid phase reads
\begin{eqnarray}
u_p \frac{d a^2}{d\eta} &=& -\frac{4}{9}\frac{\lambda}{\rm Pr St},\label{eq:a_dim}\\
a^2 u_p \frac{d u_p}{d\eta} &=& \frac{u-u_p}{\rm St}, \label{eq:up_dim} \\
a^2 u_p\frac{d T_p}{d\eta} &=& \frac{2}{3}\frac{c_p/c }{\rm Pr St}\left(\frac{T-T_p}{e^\lambda -1} - l_v\right)\lambda, \label{eq:tp_dim}\\
\frac{d}{d \eta}(n u_p) &=& 0. \label{eq:dnd_dim}
\end{eqnarray}

Boundary conditions at $\eta=0$ must be provided for liquid fueled detonations, $u = T = \rho =p \gamma M_o^2 = a = n = Y_o = 1 $, $T_p = T_1/T_o$, $u_p = u_1/u_o$ and $Y_v = 0$, considering that no prevaporization is produced in the upstream flow. Numerical simulations are computed with a marching scheme that integrates the system along $\eta$, where a prior combination of eqs.~\eqref{eq:cont_dim}-\eqref{eq:state_dim} is required to write decoupled derivatives for the evolution of flow variables. Besides the thermochemical parameters ($c/c_p$, $l_v$, $T_B$, \DMR{$Q$}, $S$, $\beta$), flow conditions must be selected with $M_1$ or $M_o = f(M_1)$ and the two-phase-flow describing parameters $\alpha_o$ and ${\rm St}$  to produce a complete solution.

In addition, iterative integration of the problem can be performed with varying input values $M_1$, until the sonic condition $M=1$ is achieved downstream and a self-sustained CJ detonation is formed at a given distance $\eta_{\rm CJ}$. A preliminary solution is shown in Fig.~\ref{fig:sample} for characteristic values of methanol liquid fuel, \DMR{presented below}. The left panel shows the evolution of velocities, where the accommodation region involves the deceleration of the disperse phase $u_p$ and acceleration of the gas phase $u$. In turn, the central panel depicts the evolution of temperatures $T$ and $T_p$, which are controlled by a combination of conduction, phase-change energy requirements and chemical reaction heat release $\dot{\Omega}$, together with a pressure decrease towards the sonic condition stage. It can be noted that the  heat release rate dominates initially over droplet heat absorption with positive temperature derivatives. However, the reaction is progressively slowed down and the final evaporating stage reduces the temperature profile as the radius $a$ progressively decays. The rightmost panel shows the evolution of droplet number density with initial accumulation owing to the strong deceleration of $u_d$, and profile of vapor mixture composition due to the evaporation and reaction processes. Full consumption of the liquid phase is achieved at $\eta \sim 5$, which nearly coincides here with the region of\del{complete} \DMR{maximum} fuel vapor\del{depletion}. Right after the shock wave, compressed unsaturated gaseous conditions are such that the vaporization rate rapidly forms a pool of vapor fuel.

The numerous physical processes competing in the two-phase compressible reactive flow at hand render a very complex problem to be analyzed, which is rapidly acknowledged by the large number of dimensionless parameters defined above. Therefore, the achievement of CJ detonation conditions is strongly conditioned by the ability to produce an effective expansion of the flow as a collective result of heat release, drag forces, gaseous mass production and endothermic phase change.

\section{Flow acceleration processes}

The present section is devoted to analyze the pathways to the sustained detonation solution. It is then fair to separately consider these two-way coupling effects, with the aim of shedding some light on their role to reach the sonic flow condition downstream, $M=1$.

\begin{figure*}[t!]
\centering
\includegraphics[width=0.9\textwidth]{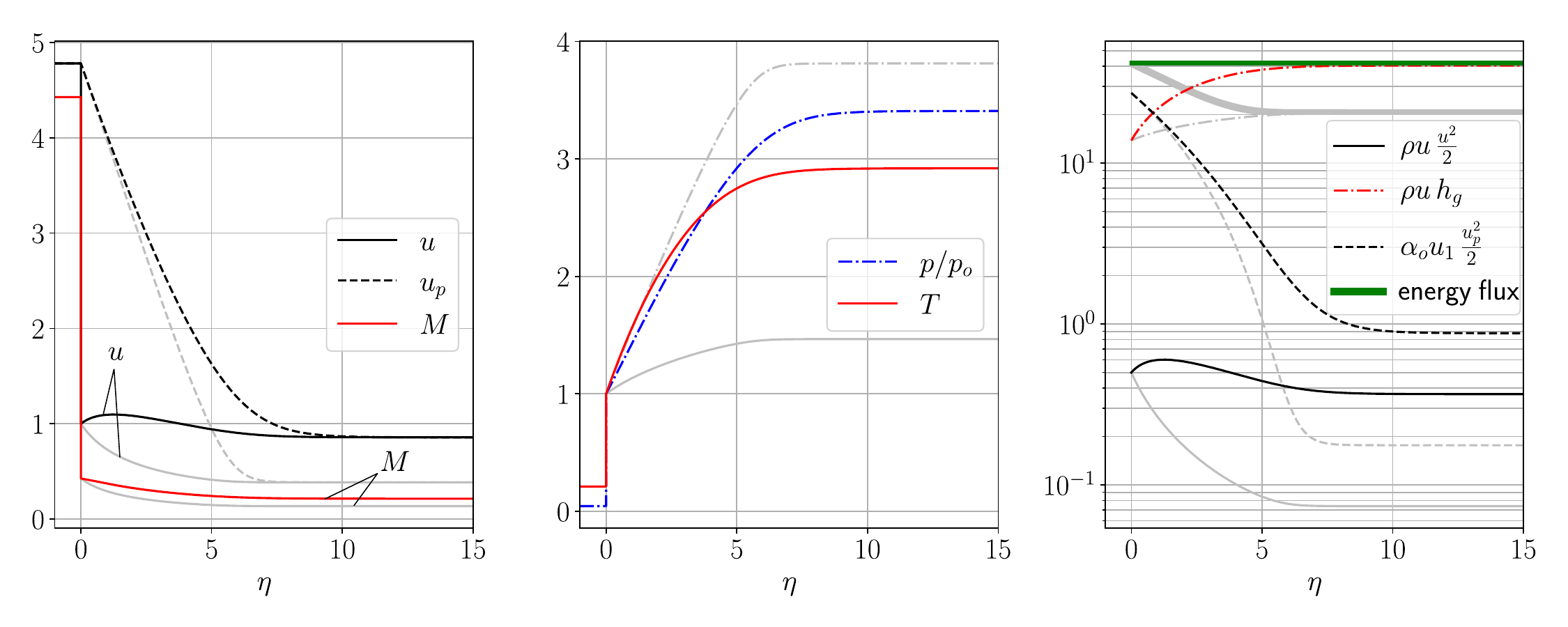}
\caption{Adaptation structure of adiabatic non-reacting particles crossing a shock with complete energetic interaction (color) and isentropic flow assumption (light gray) for $\alpha_o = 0.5$ and $M_o = 0.425$.}
\label{fig:momentum}
\end{figure*}

\subsection{Momentum exchange}

Let's first consider the isolated effect of droplet drag, owing to the disperse phase showing an instantaneous larger velocity than the gas in the post-shock region. This fact suggests that momentum exchange through viscous effects between phases, depending on the mass-loading ratio $\alpha_o$, may be able to induce an acceleration in the post-shock gas. This scenario represents the interaction of adiabatic non-vaporizing particles crossing a shock, frequently addressed as dusty shocks \cite{marble1963dynamics}. The formulation lacks the induction length introduced above, and thus, the accommodation length is the only scale of the problem and is used now to write the dimensionless coordinate $\eta$, such that ${\rm St}$ is ruled out everywhere. The set of eqs.~\eqref{eq:cont_dim}-\eqref{eq:dnd_dim} reduces to 
\begin{eqnarray}
&& \displaystyle \frac{d}{d\eta}\left( u + \frac{ T}{\gamma M_o^2 u}\right) = {\alpha_o n }(u_p-u), \\
&&\displaystyle \frac{dT}{d \eta} = \frac{\gamma -1 }{\gamma} u \frac{d}{d\eta}\left(\frac{T}{u}\right) + (\gamma -1 ) M_o^2{\alpha_o n }(u-u_p)^2, \quad \label{eq:en_mom}\\
&&\displaystyle \frac{d u_p}{d\eta} = \frac{u}{u_p}-1, \label{eq:ud_mom}
\end{eqnarray}
to solve for $u$, $u_p$ and $T$, with $\lambda = \dot{q}_p = \dot{\Omega} = Y_v = 0$, such that continuity implies $\rho u = 1$ and the ideal gas assumption $p = T/(\gamma M_o^2 u)$. On the disperse phase side, absence of vaporization shows that $a=1$ and \DMR{the dimensionless} droplet number density conservation reduces to \DMR{constant} $n u_p =$ \del{$u_1/u_o=$}\DMR{$u_1=1/f_u=$}$(2 + (\gamma-1)M_o^2)/((\gamma+1)M_o^2)$.

This simplification enables the analytical treatment of the acceleration effect. In addition, it could be fair to neglect the work of particles on the gas phase by eliminating the rightmost term in eq.~\eqref{eq:en_mom}, with the objective of reducing the interaction to a pure momentum exchange. In that case, the energy equation reduces to the isentropic condition $p = \rho^{\gamma}/(\gamma M_o^2)$. Figure~\ref{fig:momentum} shows the comparison between the isentropic gas idealization (light gray) and the complete momentum exchange including droplet work (color), for $\alpha_o = 0.5$. First, it should be noted that equilibrium conditions always imply a decrease of both the gas and disperse phase speeds depicted in the left panel. The collective momentum transfer is not capable of accelerating the gas phase, as already noted by Carrier~\citep{carrier1958shock}. In fact, global momentum conservation is achieved by a major increase in pressure (blue dot-dashed), shown in the center panel. The rightmost figure shows that the \DMR{total energy flux (thick green) is conserved when incorporating the work of particles, while the} isentropic condition does not preserve the total amount of energy \DMR{flux} (thick gray). \DMR{The latter is computed from the gas-phase kinetic energy (solid black) and enthalpy (dash-dotted red) fluxes, plus the kinetic energy flux of the disperse phase (black dashed) $\alpha \rho u_p (u_p^2/2)=\alpha_o n u_p (u_p^2/2)$. In doing so, the reader shall recall that $\rho u = 1$ and $n u_p = u_1$ in the case of pure momentum exchange.} \DMR{As a result}, one needs to account for the compression work performed from the particles to the gas through drag, such that the final gas dimensionless enthalpy $h_g = T /((\gamma-1)M_o^2)$ grows to balance the loss of kinetic energy from both phases.

Therefore, plain momentum exchange through drag forces is unable to accelerate the flow under any possible parametric configuration. However, adequate momentum exchange including its associated energetic transfer can produce an initial increase in the gas velocity for sufficiently intense shocks, as shown in Fig.~\ref{fig:momentum}~(left) for $M_o = 0.425$ ($M_1 = 4.43$).  Even though the initial relaxation stage can induce a small local acceleration of the gas flow, the Mach number is always a decreasing function in the case of momentum exchange, {  as it will be proven theoretically below.}

\begin{figure*}[t!]
\centering
\includegraphics[width=0.9\textwidth]{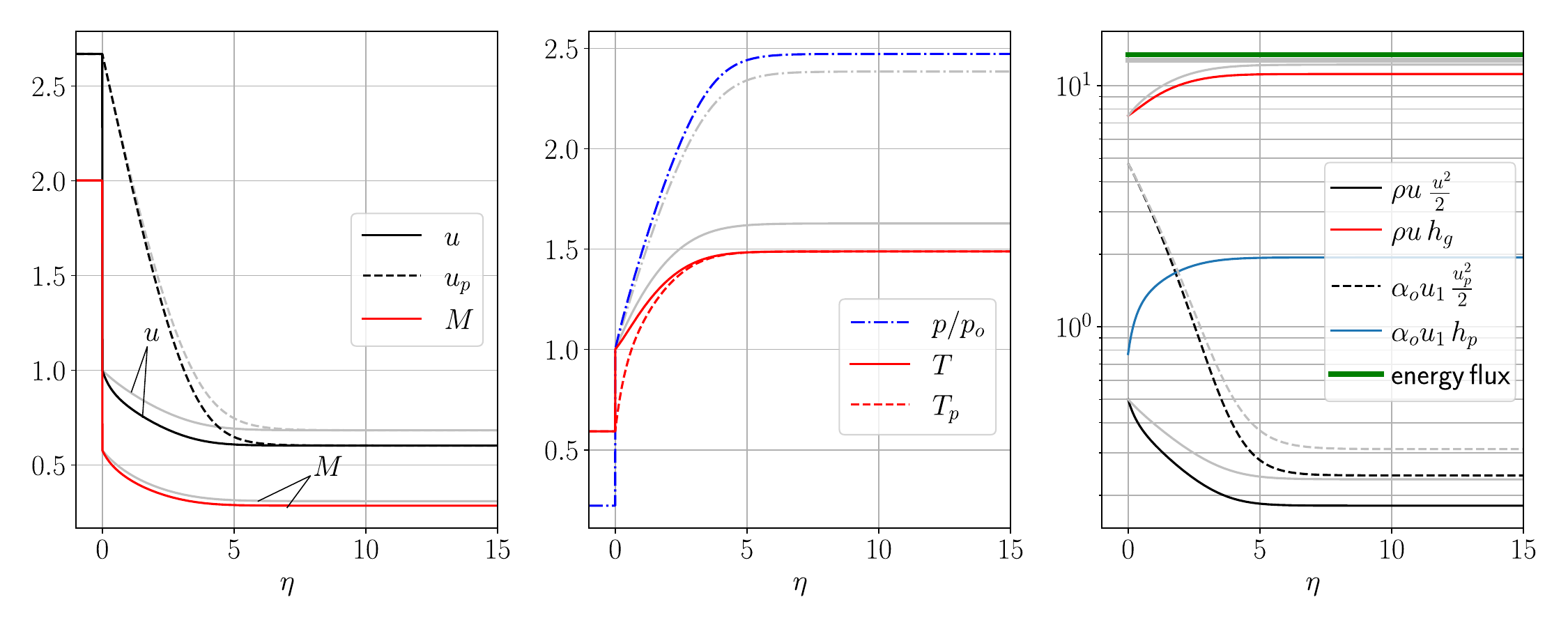}
\includegraphics[width=0.9\textwidth]{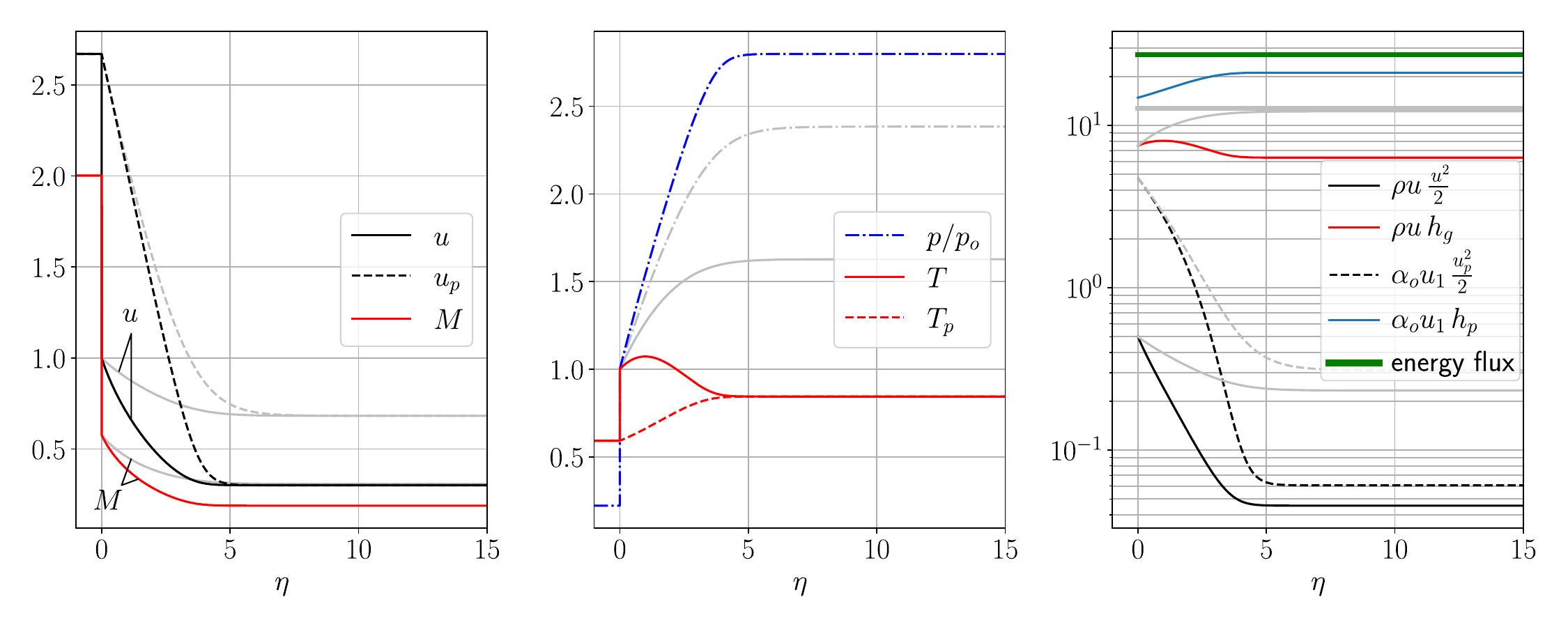}
\caption{Flow-variable evolution for lead-air (top) $c/c_p = 0.13$, and methanol-air (bottom) $c/c_p = 2.5$, for ${\rm Pr}=0.7$, $M_1 = 2$ ($M_o = 0.577$) and $\alpha_o = 0.5$.}
\label{fig:non_ad}
\end{figure*}

\subsection{Conductive heat transfer}
The incorporation of conductive heat transfer between phases does always produce an undesired effect in terms of gas-phase acceleration, due to the cold state of the particles traversing the shock compared to the compressed gas. Although the thermal energy scavenging of the particles is not expected to promote the expansion, the heat transfer effect itself is of wider interest\del{to endeavor to study} \DMR{for studying} the collective processes in the complete detonation problem. To this end, additional terms are required in the energy conservation eq.~\eqref{eq:en_mom}, 
\begin{eqnarray}
    \frac{dT}{d \eta} &=& \frac{\gamma -1 }{\gamma} u \frac{d}{d\eta}\left(\frac{T}{u}\right) + (\gamma -1 ) M_o^2{\alpha_o n }(u-u_p)^2 \nonumber \\ 
    & &- \frac{2}{3 {\rm Pr}}\alpha_o n(T-T_p),
\end{eqnarray}
where the accommodation length is still considered to be the reference scale (${\rm St} = 1$). The particle temperature evolution eq.~\eqref{eq:tp_dim} needs to be incorporated to the system of equations in the limit of no vaporization $\lambda = 0$, 
\begin{equation}
\frac{d T_p}{d\eta} = \frac{2 c_p/c}{3 {\rm Pr}}\frac{(T-T_p)}{u_p}. \label{eq:tp_heat}
\end{equation}
It should be noted that the only parameter in this case arises from the aforementioned competition of accommodation and heating scales $\ell_a/\ell_h = 2c_p/(3c{\rm Pr})$, besides the shock intensity $M_o = f_M(M_1,\gamma)$.

\begin{figure*}[t!]
\centering
\includegraphics[width=0.9\textwidth]{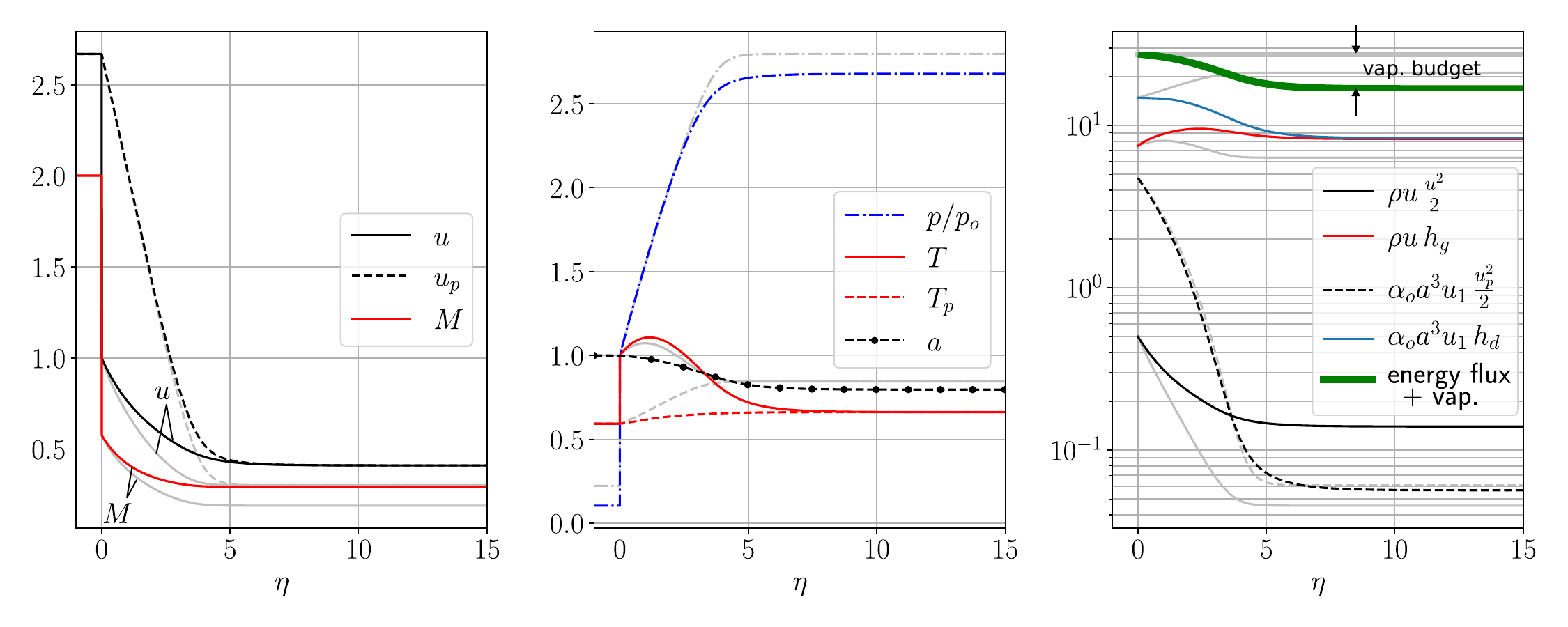}
\includegraphics[width=0.9\textwidth]{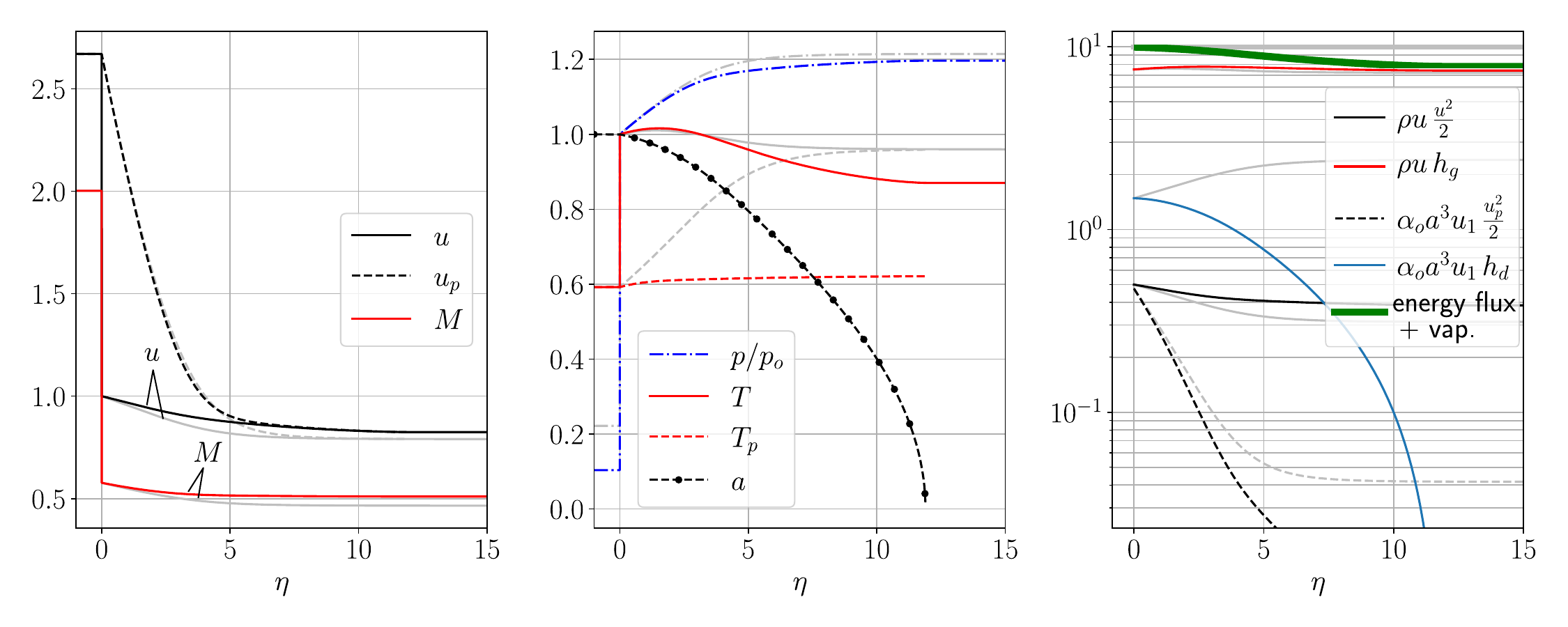}
\caption{Flow-variable evolution for vaporizing methanol-air droplets (color), compared with non-vaporizing case (light gray). $M_1 = 2$ ($M_o = 0.577$) with large mass-loading ratio $\alpha_o = 0.5$ (top) and low mass-loading $\alpha_o = 0.05$ (bottom).}
\label{fig:vap}
\end{figure*}

Figure~\ref{fig:non_ad} shows the evolution of the post-shock variables for $M_o = 0.577$ and a mass-loading ratio of $\alpha_o = 0.5$ compared to the corresponding adiabatic case (gray lines). Variation of the ratio $\ell_a/\ell_h$ modifies the evolution of the two-way coupling flow by requiring more or less energy to heat-up the disperse phase. Lead-air properties $c/c_p=0.13$, ${\rm Pr}=0.7$ are used in Fig.~\ref{fig:non_ad}~(top) for illustrative purposes of large scale separation $\ell_a/\ell_h \simeq 7.3$. This is consistent with the fast heating process of the particles, where $T_p$ rapidly matches the gas-phase temperature compared to deceleration of $u_p$. The dimensionless enthalpy \DMR{flux} of the disperse phase $\DMR{\alpha \rho\, u_p\,} h_p = \alpha_o \DMR{u_1} (c/c_p) T_p /((\gamma-1)M_o^2)$ is one order of magnitude smaller than that of the gas phase $h_g$, owing to the small ratio of specific heats. Therefore, the decrease of $h_g$ with respect to the adiabatic case is small. However, this effect renders a non-negligible decreasing trend of the final flow temperatures ${T}_\infty$ for growing  ratios $c/c_p$. Non-vaporizing methanol droplets $c/c_p \simeq 2.5$ (water values rise up to $c/c_p \simeq 4.2$) are used to analyze small values of $\ell_a/\ell_h = 0.38$ in Fig.~\ref{fig:non_ad}~(bottom). In that case, the final temperature is strongly reduced owing to the greater thermal inertia of droplets, that are initially colder than the compressed gas. This effect also produces a greater overpressure compared to the adiabatic scenario (light gray) \cite{miura1985development}. Moreover, the enthalpies of both phases are comparable and an important decrease is required in the gas phase to\del{produce} \DMR{grant} the heating\del{in} \DMR{of} the disperse particles. Although this decreasing temperature trend with reduced $\ell_a/\ell_h$ could be translated into a reduction of the speed of sound $\sqrt{\gamma R T}$, and subsequent increase of the local Mach number, the cooler scenario implies a deceleration of the flow owing to thermal contraction and continuity yielding a smaller Mach number for \DMR{the resulting lower} temperature.

\subsection{Mass transfer}
Finally, the particle evaporation process is a source of gaseous mass into the carrier flow that generates a relevant acceleration, while this same phase-change process requires an augmented heat budget that contracts and decelerates the flow. Therefore, in order to understand the mechanisms accelerating the gas phase due to the interaction with the disperse particles, these competing terms need to be analyzed. The gas-phase non-reactive set of eqs.~\eqref{eq:cont_dim}-\eqref{eq:yv_dim} and \eqref{eq:state_dim} and the disperse phase evolution eqs.~\eqref{eq:a_dim}-\eqref{eq:dnd_dim} need to be solved  with $\dot{\Omega}=0$, which again lacks chemical scaling (${\rm St}=1$). The evaporating droplets incorporate a new set of parameters, be the dimensionless boiling temperature $T_B$, latent heat of vaporization $l_v$, and Lewis number of the vapor fuel ${\rm Le}_v$.

Figure~\ref{fig:vap} shows the effect of incorporating the vaporization process through computations performed with $M_1 = 2$ and tentative values for methanol droplets $L_v \simeq 1100$~(kJ/kg), $c/c_p =2.5$, ${\rm Le}_v = 1.2$, and $T_B \simeq 375/T_o$, given that its dimensional boiling temperature ranges from $337\, K$ at 1 bar to $400\, K$ at 8 bar. Top panels depict the evolution of the vaporizing scenario (color) compared to the previous non-vaporizing heat-transfer case (light gray) for $\alpha_o = 0.5$, a large mass-loading ratio. The reader should recall that it implies a pre-shock relation of liquid to gaseous mass $\alpha = (\rho_o/\rho_1)\alpha_o \gg 1/S$, much larger than the stoichiometric relation. In this case, the equilibrium velocity is greater than the non-adiabatic particle case owing to the acceleration of the flow via gaseous mass production. The final Mach number also increases through the combined effect of acceleration and temperature reduction of the flow, which lowers the local speed of sound. This temperature decay depends on the amount of liquid mass to be vaporized $\alpha_o$ and the complete or partial achievement of the phase-change process. Some of the thermal energy transferred from the gaseous carrier is devoted to the liquid-phase temperature increase up to the boiling point, and the rest is required to overcome the latent heat of vaporization. Therefore, the overall thermal and kinetic energy is not maintained constant here, as part of the budget is incorporated to the formation of the gas.

In addition, the lower panels of Fig.~\ref{fig:vap} depict the evolution for a mass-loading ratio characteristic of detonation applications, $\alpha_o = 0.05$. There, the mismatch with the non-vaporizing case is smaller, and the enthalpy of the carrier gas suffices to fulfill the vaporization of the total mass of liquid. Note that the droplet radius $a$ vanishes at $\eta\simeq 12$, and that the liquid-phase energy computation scales with the amount and volume of droplets. The energy difference from post shock to equilibrium (green thick line) is $\Delta E = 2.13$, which equals the vaporization budget $\simeq 2.17$,
\begin{equation}
\frac{2 \alpha_o l_v}{3 {\rm Pr} M_o^2(\gamma-1)}\int_0^\infty n a \lambda d\eta ,
\end{equation}
with subtle differences attributed to the exact modeling and \del{parameter selection} \DMR{numerical integration} of the vaporization mechanism. 

Finally, it is essential to remark that the incorporation of the two-phase mass exchange process causes two-fold effects. It produces an additional acceleration of the carrier phase via volume generation, and a further cooling and contraction of the flow as heat is transferred to vaporization. Although this process results in a comparative increase of the equilibrium Mach number $M(\eta \rightarrow\infty)$ to the previous heat-exchange scenario, the post-shock adaptation layer is unable to produce a positive value of $d M/d\eta$ for realistic properties of liquids of interest. Therefore, the acceleration-to-cooling ratio of vaporizing flows cannot render the evolution to sonic conditions in regular \DMR{non-reactive} situations.  

{ 
\subsection{Theoretical extension}

The specific flow-acceleration studies shown above have been confronted to their ability to fulfill theoretical conservation of physical quantities upon the achievement of the equilibrium conditions after the relaxation layer. Nonetheless, further comparisons can be made, in the context of flow acceleration via particle interaction after a shock, with seminary works as those of Carrier \cite{carrier1958shock} and Rudinger \cite{rudinger1964some}. 

Let's first consider the dimensionless momentum and energy conservation equations immediately after the shock discontinuity, where vaporization $\lambda =0$ and chemical reaction $\dot{\Omega} = 0$ are still frozen, 
\begin{eqnarray}
    \frac{d}{d\eta}\left(u + \frac{T}{\gamma M_o^2 u} \right) &=& - \alpha_o \frac{u_1}{u_o}\left(\frac{u}{u_p}-1\right), \label{eq:ap_mom}\\
    \frac{d T}{d\eta} &=& \frac{\gamma-1}{\gamma} \left(\frac{dT}{d\eta} - \frac{T}{u} \frac{du}{d\eta}\right) - \frac{2 \alpha_o}{3 {\rm Pr}} \frac{u_1}{u_o}\frac{(T-T_p)}{u_p} \nonumber \\ 
    & &+ \alpha_o (\gamma-1)M_o^2 \frac{u_1}{u_o}\frac{(u-u_p)^2}{u_p},\label{eq:ap_ene}
\end{eqnarray}
where $\rho u = 1$, $n u_p = u_1/u_o$ and $p = \rho T$ expressions have been used. Both equations can be rearranged to eliminate the temperature derivative, such that the evolution of the carrier velocity is
\begin{equation}
    \frac{du}{d\eta} = \frac{\alpha_o \frac{u_1}{u_o}\left[\frac{2}{3{\rm Pr}} \frac{(T-T_p)}{M_o^2 u_p u} - \left(\frac{u}{u_p}-1\right) - (\gamma-1)\frac{(u-u_p)^2}{u_p u} \right]}{1 - \frac{T}{M_o^2 u^2}},
\end{equation}
and can be evaluated at $\eta = 0$ with $u = T = 1$, and $u_p = u_1/u_o$ and $T_p = T_1/T_o$ provided by Rankine-Hugoniot jump conditions,
\begin{equation}
    \frac{u_1}{u_o} = \frac{ 2 + (\gamma-1) M_o^2}{(\gamma+1) M_o^2}, \quad \frac{T_1}{T_o} = \frac{[2 + (\gamma-1)M_o^2][2\gamma M_o^2 - (\gamma-1)]}{(\gamma+1)^2 M_o^2}.
\end{equation}
Therefore, direct substitution of these values allows us to explore the conditions for velocity increase after the shock, writen through the inequality $du/d\eta |_{\eta = 0} > 0$ and only satisfied if 
\begin{equation}
    M_o^2 < \frac{(2 - \frac{2}{3{\rm Pr}})(\gamma-1) }{(3\gamma -1) + \frac{2 \gamma}{3{\rm Pr}}(\gamma-1)},
    \label{eq:Mo_c}
\end{equation}
rarely achieved in practical cases. This expression is the equivalent counterpart found for $M_1$ by Rudinger\cite{rudinger1964some} [Eq.~(12) therein], which can be recovered \DMR{when $2\gamma < 3{\rm Pr}$} by direct substitution in eq.~\eqref{eq:Mo_c} of the normal shock relation $M_o^2 = (2+(\gamma-1)M_1^2)(2\gamma M_1^2 - (\gamma-1))^{-1}$, and is reproduced here for the sake of completeness
\begin{equation}
M_1^2 > \frac{2\gamma + (\gamma -1)\kappa}{(\gamma-1)(1-\gamma\kappa)},
\label{eq:rudinger}
\end{equation}
with $\kappa = 2/(3{\rm Pr})$ in our present formulation. 
 In the absence of conductive heat transfer between phases, the critical value for gas-phase acceleration after the shock reduces to $M_o^2 < (2\gamma-2)/(3\gamma-1)$, which is approximately $M_o\lesssim 0.5$ for $\gamma = 1.4$. This critical condition can be observed to be met in Fig.~\ref{fig:momentum}.

\begin{figure}[t!]
\centering
\includegraphics[width=0.95\linewidth]{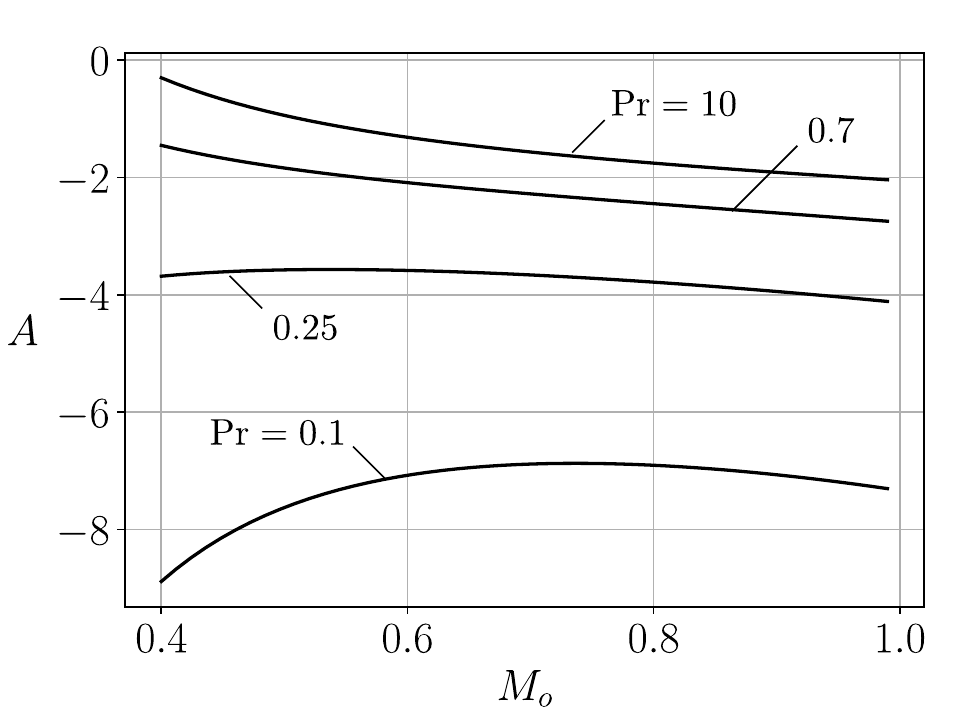}
\caption{   Initial Mach number derivative $A = dM/d\eta|_{\eta=0} / ( \alpha_o M_o/2)$ for different shock intensities under various Prandtl numbers.}
\label{fig:dM}
\end{figure}

Nevertheless, an increase in the flow velocity due to drag-compression effects of the two-phase system does not necessarily imply its progression towards sonic conditions, given that the Mach number is additionally conditioned  by the local speed of sound $\sqrt{\gamma R T}$ and its evolution is controlled by
\begin{equation}
    \frac{d M}{d\eta} = M_o\left[\frac{1}{\sqrt{T}}\frac{du}{d\eta} - \frac{u}{2\sqrt{T^3}}\frac{dT}{d\eta} \right].
\end{equation}
Direct substitution of the derivatives from rearranged eqs.~\eqref{eq:ap_mom}-\eqref{eq:ap_ene} and post-shock values of the variables at $\eta = 0$ produce the expression for Mach number evolution,
\begin{eqnarray}
    \left. \frac{dM}{d\eta}\right|_{\eta = 0} &=& \frac{\alpha_o M_o}{2}\left[ \frac{2}{3{\rm Pr}}\left(1-\frac{T_1}{T_o}\right)\left(\frac{\gamma+1}{M_o^2-1} + \gamma \right) \right. \nonumber \\ 
    & &\left. - (\gamma-1) M_o^2\left(1-\frac{u_1}{u_o}\right)^2 \left(\frac{\gamma+1}{M_o^2-1} + \gamma \right) \right. \nonumber \\
    & & \left. - \frac{\gamma+1}{M_o^2-1}M_o^2\left(1-\frac{u_1}{u_o}\right) \right].
\end{eqnarray}

Final evaluation of the RHS terms inside the brackets, see Fig.~\ref{fig:dM}, shows that $dM/d\eta|_{\eta=0}$ is always negative for combinations of $M_o \in [0.4,1]$ (subsonic normal post-shock) and ${\rm Pr}\in[0.1,10]$.

}

\section{Chapman-Jouguet detonations}

All things considered, the chemical reaction rate remains essential to the attainment of sonic conditions in two-phase flows, namely the Chapman-Jouguet detonation. For the sake of simplicity, the aforementioned properties of methanol will be retained in the following without substantial loss of generality of the study. Nevertheless, the reacting extension of the problem now prescribes the induction length $\ell_i$ and, thus, involves the inertia controlling parameter ${\rm St}$, eluded so far. The complete set of eqs.~\eqref{eq:cont_dim}-\eqref{eq:dnd_dim} shows that new reactive parameters must be introduced ($\beta$, \DMR{$Q$}, $S$). Nevertheless, the dimensionless formulation referred to post-shock conditions forces the adequate modification of these parameters for varying shock intensities, such that pre-shock characteristic values $\tilde{\beta} = (T_o/T_1)\beta = 18$, $\DMR{\tilde{Q} = (T_o/T_1)Q}= 6.5$, \DMR{$\tilde{l}_v = (T_o/T_1)l_v = 3.67$} and $S = 6$ are maintained constant as used in the following if not stated otherwise.

\begin{figure}[t!]
\centering
\includegraphics[width=\linewidth]{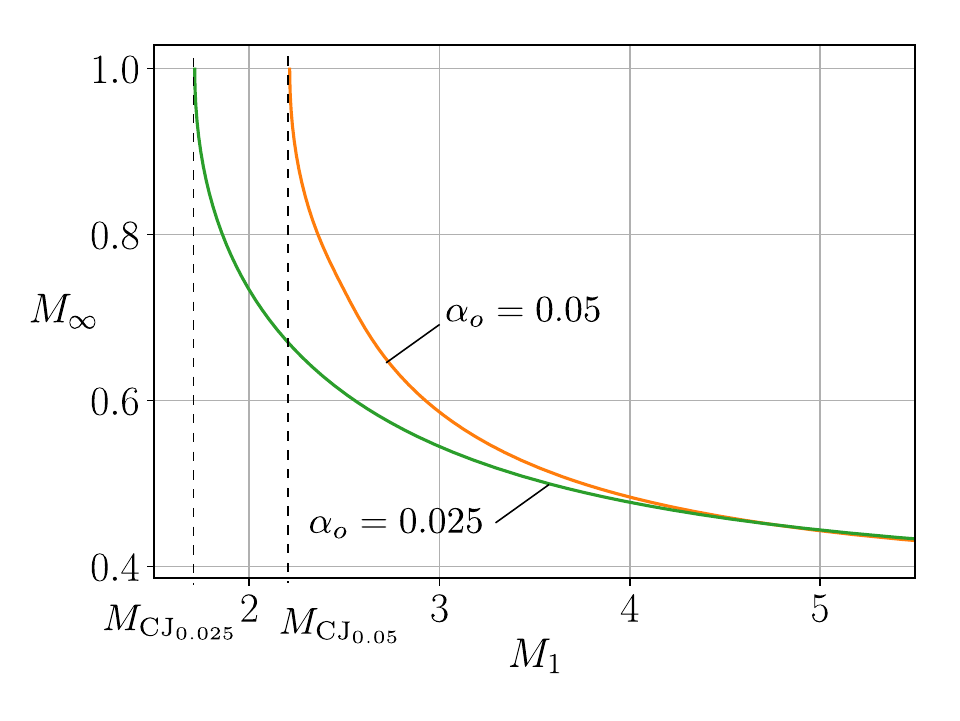}
\caption{  Relation between selected upstream Mach number $M_1$ and downstream equilibrium value $M_\infty$, as computed for iterative shooting method, with Stokes number ${\rm St}= 0.5$ and $\alpha_o = 0.025, 0.05$.}
\label{fig:unique}
\end{figure}

The system of first-order ordinary differential equations (parabolic degeneration of the N-S eqs.) with the aforementioned boundary conditions is solved with an iterative shooting method that selects $M_1$ to aim for the sonic condition downstream $M_\infty\rightarrow 1$, as presented in the sample computation of Fig.~\ref{fig:sample}.  The multiple non-linear physical processes involved in the reactive two-phase-flow suggest that the uniqueness hypothesis should be addressed. A set of parameters and upstream properties can be selected as describing conditions of the problem, with the propagation Mach number $M_1$ the varying parameter that allows to find the CJ state. In particular, the relation between $M_1$ and downstream equilibrium Mach number is shown to be monotonous in Fig.~\ref{fig:unique}. There, computations provide overdriven solutions for $M_1> M_{\rm CJ}$ (with subsonic equilibrium region $M_\infty < 1$, CJ solutions for $M_1 = M_{\rm CJ}$ (sonic equilibrium flow $M_\infty = 1$), or diverging invalid computations for $M_1 < M_{\rm CJ}$ (sonic transition at pre-equilibrium states with $dM/d\eta \neq 0$). As far as for all the computations explored in this work, the behavior is analogous and only one value of $M_{\rm CJ}$ propagation is found for each selected two-phase flow conditions. Nevertheless, it may be of particular interest to explore limiting cases and pathological detonation regimes that may give rise to feasible transonic conditions in the relaxation region and provide additional self-sustained steady solutions.

\begin{figure*}[t!]
\centering
\includegraphics[width=0.9\textwidth]{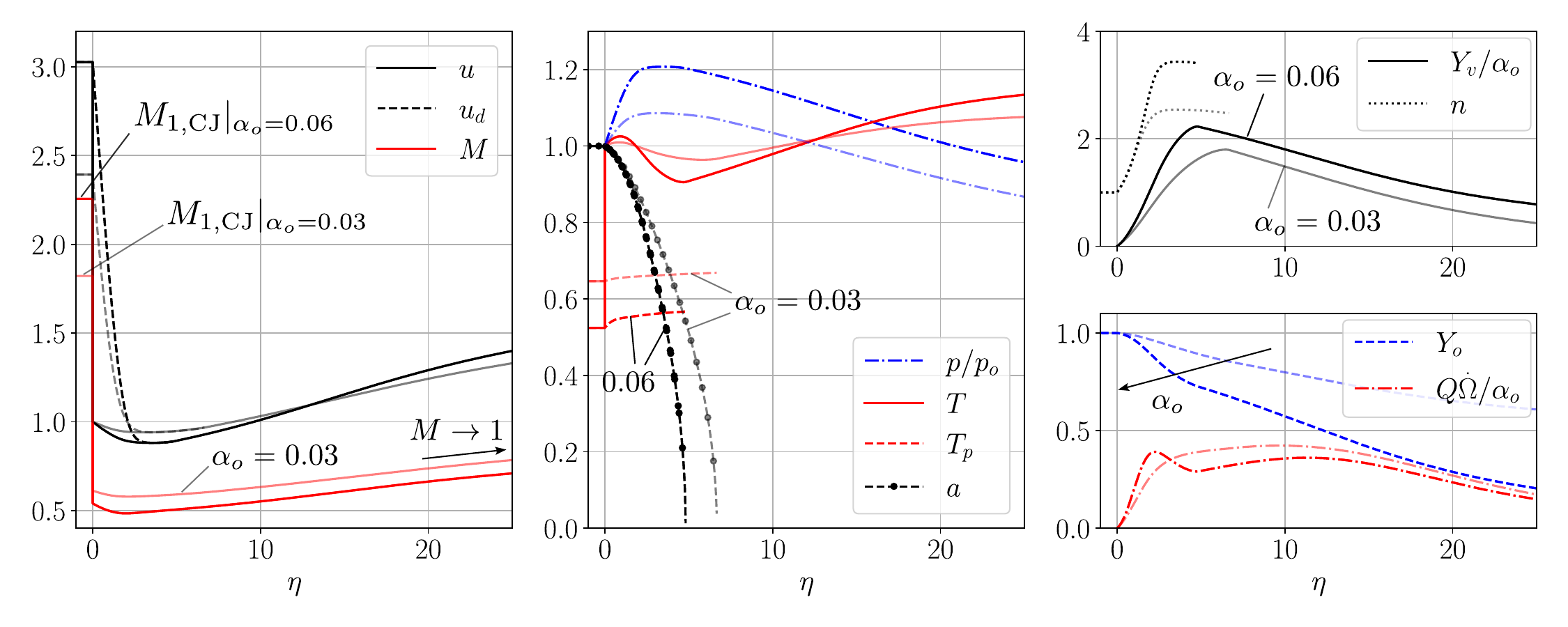}
\caption{Parametric study of Chapman-Jouguet detonation conditions for ${\rm St}=0.5$ and varying mass-loading $\alpha_o = [0.03, 0.06]$.}
\label{fig:alpha}
\end{figure*}

The following analysis of the CJ detonation structure in the presence of droplets is subject to the selected thermochemical properties of the liquid fuel ($c/c_p$, $\tilde{l}_v$, $\tilde{T}_B$, $\tilde{\beta}$, \DMR{$\tilde{Q}$}, $S$). Therefore, the two controlling parameters considered here are the relative amount of liquid mass $\alpha_o$, and the inertia of the disperse phase ${\rm St}$, which can be selected independently with appropriate combinations of the number of droplets and their size. However, the propagation Mach number is the eigenvalue of the problem that provides CJ conditions, so that $M_o$ is no longer an adjustable parameter. 

First, variation of $\alpha_o = [0.03, 0.06]$ is presented in Fig.~\ref{fig:alpha}, with major implications to the overall adaptation layer. In particular, increasing $\alpha_o$ modifies the intensity of liquid-to-gas exchange effects and produces a variation of the final equilibrium state of the flow field ($T$, $u$, $p$, ...). {  Moreover, the overall equivalence ratio of the mixture traversed by the shock can be defined as 
\begin{equation}
    \phi = \frac{Y_v /Y_{Oo}}{(Y_v/Y_{Oo})_{st}} = s \alpha_o \frac{\rho_o}{\rho_1},
\end{equation}
which is calculated as a function of the final state itself $\rho_o/\rho_1 = f_u(M_1,\gamma)$ whenever $\alpha_o$ is prescribed.} This, in turn, forces different CJ conditions as shown by the variable discontinuities at $\eta=0$ for the two cases involved. However, the inner structure remains nearly unaffected from the fuel lean case {  $\phi = 0.43$} ($\alpha_o = 0.03$), with excess of oxidizer mass fraction $Y_O$ downstream, to the fuel-rich case {  $\phi = 1.1$} ($\alpha_o = 0.06$) where oxidizer is depleted \DMR{downstream} leaving vaporized fuel behind.

\begin{figure*}[t!]
\centering
\includegraphics[width=0.9\textwidth]{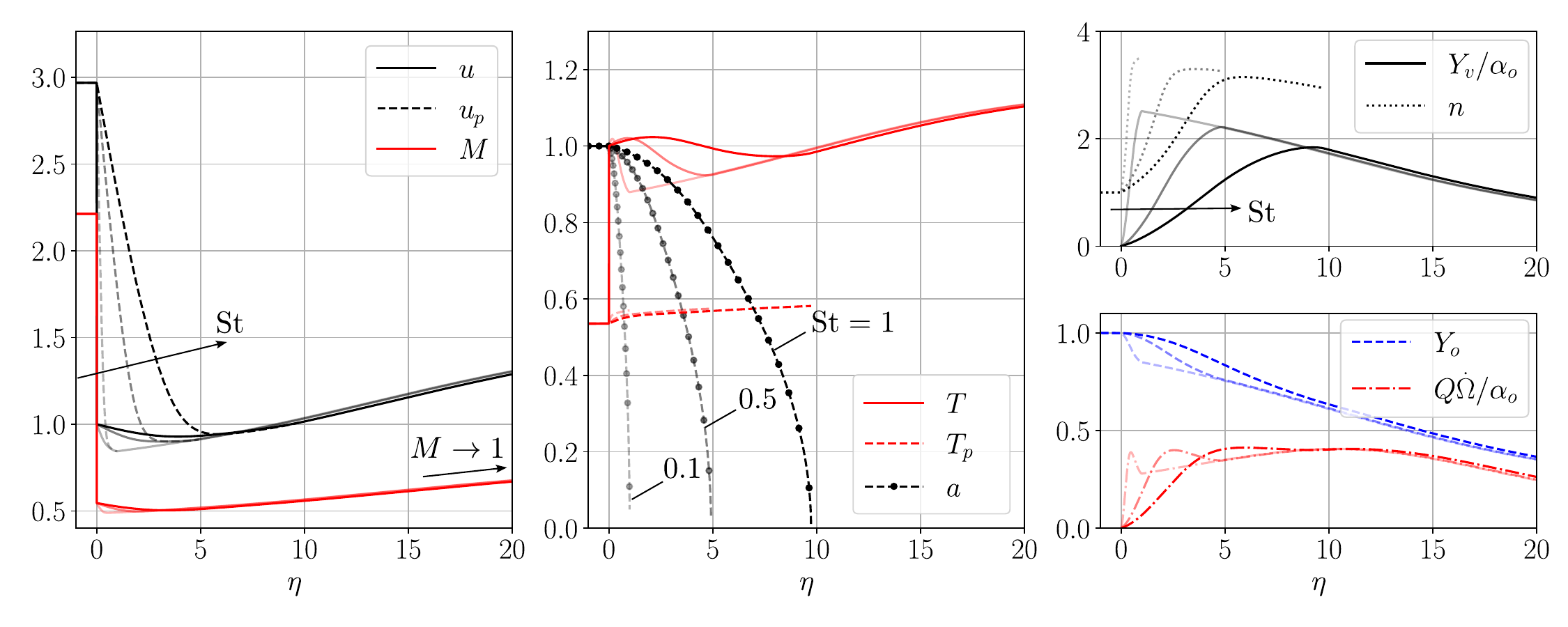}
\caption{Parametric variation of Chapman-Jouguet detonation conditions with Stokes number ${\rm St}=[0.1, 0.5, 1]$ and $\alpha_o = 0.05$.}
\label{fig:stokes}
\end{figure*}

Contrarily, the variation of the relation of droplet inertia to the chemical reaction rate through the Stokes number shows, in Fig.~\ref{fig:stokes}, that the adaptation layer is strongly affected by the competing heating, vaporization, accommodation and reaction times. These changes translate into shorter regions and larger fuel vapor accumulation for low ${\rm St}=0.1$, where the disperse phase rapidly matches the dynamics of the carrier gas, and vaporizes shortly after the shock passage. Moreover, one order of magnitude larger values, ${\rm St} = 1$, elongate the structure \DMR{of vaporization about} ten times while preserving the same equilibrium conditions. In fact, the CJ conditions remain unaltered (same $M_1$ or same $M_o$) and the propagation of the self-sustained planar detonation is shown here to be independent of the reaction-inertia parameter, ${\rm St}$. Nevertheless, very large droplet sizes, such that their accommodation time is long compared to the induction time ${\rm St}\gg 1$, may undergo partial evaporation and burning of fuel to achieve CJ conditions before completing their depletion and are not considered here.

From this canonical perspective, one should refrain from providing optimum droplet diameters and other dimensional quantities as predictors of global behaviors. It is obviously even more complicated when additional length scales participate in the flow configuration, such as droplet fragmentation, detonation curvature, pipe size, spherical-detonation radius or other geometrical constraints. In those scenarios, the characteristic length of the structure is of greater relevance when competing with diverging-converging flow dynamics, but still dependent on the choice of fuel properties and reactive parameters.

\begin{figure*}[t!]
\centering
\includegraphics[width=\textwidth]{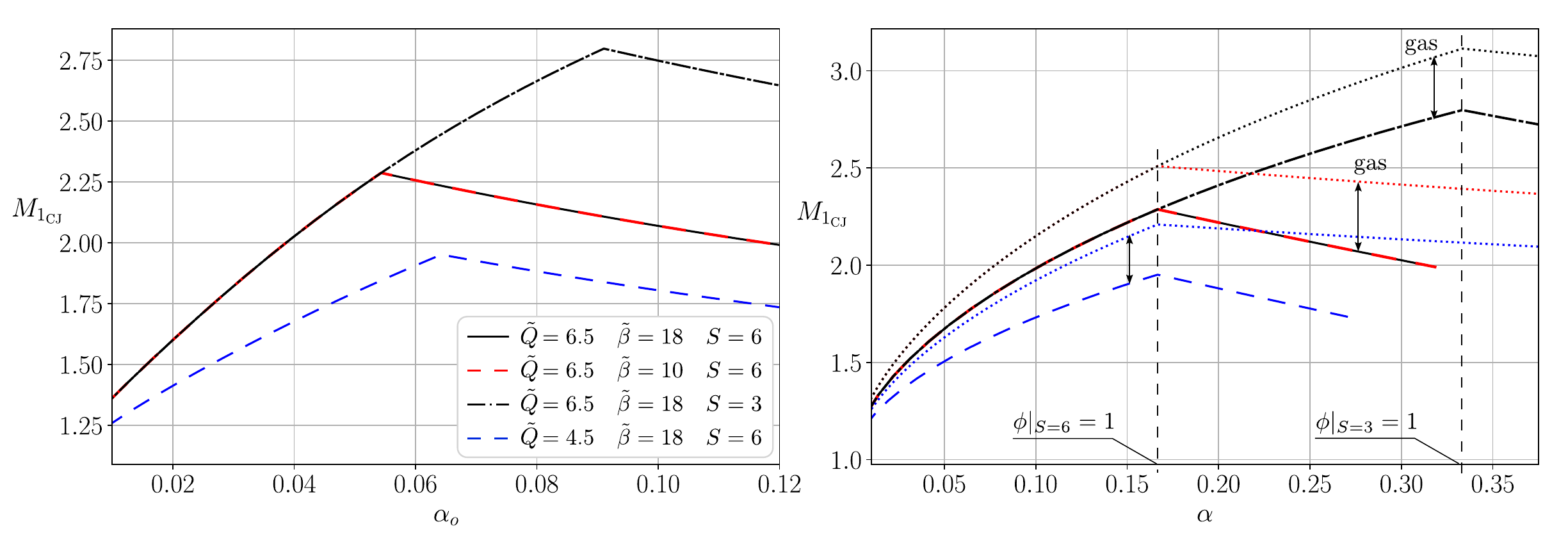}
\caption{Chapman-Jouguet propagation Mach number as a function of the mass loading ratio {  referred to post-shock conditions $\alpha_o$ (left) and pre-shock upstream mixture $\alpha$ (right)}; base case with \DMR{$\tilde{Q} = 6.5$}, $\tilde{\beta} = 18$ and $S=6$ (solid black), compared to the variation of: $\tilde{\beta}$ (dashed red), $S$ (dash-dotted black), and \DMR{$\tilde{Q}$} (dashed blue). Equivalent gaseous-mixture CJ conditions are depicted in thin dotted lines (right).}
\label{fig:Mcj}
\end{figure*}

To conclude, CJ-state variation is shown in Fig.~\ref{fig:Mcj}~(left) for a set of computations, where the propagating Mach number of the self-sustained planar detonation is modified by changes in the aforementioned mass-loading ratio $\alpha_o$. However, it should be noted that modification of the Zel'dovich number $\tilde{\beta}=10$ (dashed red) changes the sharpness of reaction build-up and strongly affects the induction length, though it does not produce a change from the detonation equilibrium conditions of $\tilde{\beta} = 18$ (solid black). Secondly, modification of the stoichiometric parameter $S$ affects the amount of oxidizer consumed per unit fuel so that the maximum of propagation conditions is consequently shifted towards higher $\alpha_o$ when $S$ is reduced (dash-dotted black). Note that the $M_{1_{CJ}}$ remains invariant in the fuel-lean side $\alpha_o \lesssim 0.06$. Finally, the reduction of the chemical heat release referred to shared upstream properties to \DMR{$\tilde{Q} = 4.5$} reduces the overall intensity of the self-sustained detonation with an additional shift to the peak of propagation. This latter effect is explained by the unmodified phase-change properties of the liquid fuel while attaining a lower heat of combustion, which set a new balance for the competing endothermic and exothermic effects that prescribe the relaxation-detonation structure and equilibrium. 

Nevertheless, a more comprehensive representation is depicted in Fig.~\ref{fig:Mcj}~(right) when translating the results to the upstream loading ratio $\alpha = \alpha_o (\rho_o/\rho_1) \gg \alpha_o$, given that the transformation depends on the degree of compression of the gas flow in the Neuman spyke and, thus, on the propagation Mach number $M_{1_{CJ}}$. Therefore, a common upstream-mixture description is shown for the variation of the mass-loading ratio $\alpha$. Decrease of $S$ from 6 (solid black) to 3 (dash-dotted black), moves the stoichiometric value $\phi=1$ towards higher amounts of injected fuel $\alpha = 1/S \simeq 0.33$, and therefore the maximum CJ propagation Mach number. Moreover, diminishing the heat release to \DMR{$\tilde{Q} = 4.5$} (dashed blue) does not modify the mass-loading ratio of stoichiometry, $\alpha \simeq 0.16$, but lowers $M_{1_{CJ}}$ consequently. The propagation Mach numbers of equivalent gaseous detonations (same equivalence ratio $\phi$ and combustion properties) have been plotted (thin dotted) and compared with arrows to offer a contrast of the $M_{1_{CJ}}$ decay \DMR{when including fuel droplets}. It is arguable that strong modifications must be attained as a non-negligible part of the available heat budget must be employed to heat-up and vaporize the liquid fuel, with no return to the processes that sustain the detonation.

All things considered, any adequate characterization of the two-phase flow needs a complete prescription of physico-chemical parameters and  non-dimensional strategies allow for their reduction to a smaller set of controlling parameters, which involves insightful information on competing scales of the processed involved. In the present configuration, accommodation, heating, vaporization and induction scales can be properly compared to analyze the inner relaxation structure of the detonation. In addition, overall balance and accurate computation of equilibrium conditions call for complete consideration two-phase exchange of mass, momentum and energy models, which are essential to represent key features and calculate CJ states.

\section{Concluding remarks}

A systematic description of two-phase flow interaction with normal shocks and detonations, where fuels are originally present in disperse phase, is made available under the perspective of competing scales of the physical processes involved. A one dimensional steady formulation is presented to identify the planar base solutions that may serve for further studies on stability, curvature effects, and simplifying modeling efforts. In that regard, and given realistic material properties, several concluding remarks can be extracted. 

Mass, momentum and energy exchange between phases can be of the uttermost importance to represent the evolution of the relaxation region faithfully. First, particles momentum when traversing a shock discontinuity cannot accelerate the compressed flow in most realistic cases. However, this exchange provides an additional flow temperature increase owing to the compression work that should not be neglected with popular non-slip flow simplifications (non-conservative) between phases. Second, heat transfer is a twofold contribution to flow cooling, thermal compression and deceleration, which typically flows from the gas carrier heated after the shock towards the disperse phase that remains thermally unaffected in first instance. On top of this, pure conductive heating of particles can be combined with an endothermic phase-change process that additionally contributes to the thermal energy budget decay. However, great differences in density are typically involved in evaporation ($\rho/\rho_p\ll 1$) and induce relevant volume generation owing to the mass exchange, which can accelerate the flow and partially reduce the cooling contraction.

Finally, the variation of the main parameters of the problem $\rm{St} $ and $\alpha_o$ has particular implications on the evolution of flow variables towards the CJ state. However, the initial out-of-equilibrium conditions prescribed by the shock intensity are key to these configurations, as one value of $M_o = f(M_1)$ is responsible for the achievement of sonic conditions \DMR{downstream}. Therefore, the dependence of the relevant flow variables with $M_o$ after the shock is studied.
The chemical reaction must overcome these effects to provide sonic Chapman-Jouguet conditions which, in turn, are heavily conditioned by the amount of liquid fuel mass seeded in the flow, $\alpha_o$. However, particle inertia, typically controlled by droplet size, \DMR{and chemical activation energy, controlled by the reduced Zel'dovich number, are} essential to describe the accommodation-reaction layer of the detonation through the controlling parameter ${\rm St}$ but rather inconsequential to the prescription of CJ conditions in planar detonations whenever full vaporization is achieved ahead of the sonic region.

The present formulation can be exploited to infer the scales and base solutions in multiple problems of technological interest, \textit{e.g.} partially prevaporized flows, detonation mitigation or metal-particle combustion. Additionally, the results offered here directly open the path to future contributions on stability studies, curvature effects and higher-dimensional extensions required to produce quantitative predictions of liquid fueled detonations.

\begin{acknowledgments}
The author would like to thank A.L. Sánchez and F.A. Williams for their valuable insight into this problem and hosting him at MAE - UCSD during part of this work (2022), as well as C. Huete and A. Domínguez-González for fruitful discussions. 

This work was supported by project TED2021-129446B-C43 funded by MCIN/AEI / 10.13039 / 501100011033 and European Union NextGenerationEU/PRTR, and APOYO-JOVENES-21-DUTWBW-98-U5TZN7 funded by the Madrid Government (Comunidad de Madrid-Spain) under the Multiannual Agreement with UPM (CHAC-CM-UPM). The stay of the author at UCSD (2022) was supported by José Castillejo Fellowship CAS21/00518.
\end{acknowledgments}

\section*{Data Availability Statement}
The data that support the findings of this study are available from the corresponding author upon reasonable request.

\nocite{*}
\bibliography{aipsamp}

\end{document}